\documentclass[aps,prab,reprint,superscriptaddress,longbibliography]{revtex4-2}
\usepackage{graphicx}
\usepackage{amssymb,amsmath}
\usepackage{xcolor,paralist,booktabs,gensymb}
\usepackage[colorlinks=true,linkcolor=black,filecolor=black,urlcolor=black,citecolor=black]{hyperref}
\usepackage[capitalize]{cleveref}
\usepackage{placeins}
\crefname{section}{Sec.}{Secs.}
\Crefname{section}{Section}{Sections}
\crefname{subsection}{Sec.}{Secs.}
\crefname{appendix}{Appendix}{Appendices}
\crefname{equation}{Eq.}{Eqs.}
\crefname{figure}{Fig.}{Figs.}
\crefname{table}{Table}{Tables}

\graphicspath{{fig/}}


\newcommand{\Hm}{H$^-$}
\newcommand{\code}[1]{\textsc{#1}}

\begin{document}
\renewcommand{\topfraction}{0.9}\renewcommand{\dbltopfraction}{0.9}\renewcommand{\textfraction}{0.07}
\renewcommand{\floatpagefraction}{0.85}\renewcommand{\dblfloatpagefraction}{0.85}
\setcounter{topnumber}{3}\setcounter{dbltopnumber}{3}\setcounter{totalnumber}{5}
\title{Radiofrequency quadrupole vane design with a coding agent}
\author{Olivier Shelbaya}
\email{oshelb@triumf.ca}
\affiliation{TRIUMF, 4004 Wesbrook Mall, Vancouver, British Columbia, V6T 2A3, Canada}
\affiliation{Department of Physics and Astronomy, University of Victoria, Victoria, British Columbia, V8W 2Y2, Canada}
\date{\today}

\begin{abstract}
Radiofrequency quadrupole (RFQ) vane design has long rested on legacy codes and on the experience of the people who use them. This study asks whether a general-purpose coding agent, conducted by an accelerator physicist, can design RFQ vanes by the published Los Alamos procedure, and what must be checked before the result can be trusted. The test case is a compact RFQ that Los Alamos built with Grumman to accelerate 30\,mA of \Hm{} ions from 30\,keV to 1\,MeV. No published per-cell vane design for it was found. The agent replaced the cell-by-cell construction with a search over smooth vane profiles, run with existing physics codes; the physicist set the goal, chose the checks and judged which results were sound. One intermediate design failed when tracked in the computed field of its own vanes: its peak-field estimate had assumed a different vane tip from the one tracked. The final design keeps the peak surface field below the published limit on every cell of the vane body. In simulation it accelerates 89\,\% of a continuous 30\,mA beam with an assumed waterbag distribution, in the two-term field approximation, with three space-charge codes agreeing. This is comparable to the published design. Each error that mattered was found only when a result was checked another way: with a second code, a computed field or a finer grid.
\end{abstract}

\maketitle

\section{Introduction}
\label{sec:intro}

\subsection{RFQ design and its programs}

The radio frequency quadrupole (RFQ)~\cite{KT1970,Wangler2008} focuses, bunches and accelerates a
low-energy continuous ion beam in one structure. The beam dynamics is set by four vanes, whose
tips are modulated with a period that grows with the beam velocity. The Los Alamos procedure~\cite{Crandall1979,Staples1990,Wangler2008} divides
the vanes into a radial matcher, which adapts the beam to the focusing, a shaper and a gentle buncher,
which bunch it, and an accelerator. Los Alamos implemented it in a suite of programs~\cite{Crandall1988,RFQcodes}, distributed by the Los Alamos Accelerator Code Group (LAACG). \code{curli} chooses the main parameters. Within \code{parmteq}, \code{rfqgen} builds the cell table, iterating each cell's aperture, modulation and length with the synchronous particle until they are self-consistent, and \code{rfqdyn} tracks particles through the result. \code{parmteq} is the reference against which RFQs are checked. The programs do not replace the designer: ``good design requires some experience and artistry''~\cite[pp.~33--34]{Staples1990}.

Access to \code{parmteq} has been restricted since the late 1980s~\cite[pp.~144--145]{Jameson2022}, and current releases come without
source code~\cite{LAACGReadme}. Who can obtain a licence depends on more than physics. One answer is to write new programs, as the open-source LINACS does~\cite{YeeRendon2024LINACS}. This study takes another route. It keeps
\code{parmteq} as the judge of a design, and has a coding agent apply the published procedure in place of the synthesis programs. Any trusted RFQ tracking code could serve as the judge.

\subsection{Question and test case}

This study asks two things: can a coding agent, conducted by a physicist, follow the
published Los Alamos procedure, and what must be checked before its result can be trusted? Applying the procedure is not the whole task. The rest is deciding which calculations to scrutinize, which constraints matter, and which discrepancies need investigation.

The test case is the 425\,MHz \Hm{} RFQ that Los Alamos
National Laboratory designed and built with Grumman Space Systems in 1988~\cite{Schrage1988LINAC,Schrage1989NIMB}. It accelerates 30\,mA from 30\,keV to 1\,MeV in 1.00\,m, at a peak surface field of 37.3\,MV/m, 1.87 times the Kilpatrick limit~\cite{Kilpatrick1957}. Its short RF pulses, at a 0.025\,\% duty factor, allow that limit to be exceeded. To shorten the RFQ its designers lengthened the shaper and shortened the gentle buncher~\cite{LA10809,LA11295}, which made the output energy spread more dependent on the beam current~\cite[pp.~36--37]{Staples1990}.

The machine is specified (\cref{tab:spec}) and well documented~\cite{Schrage1989NIMB,OShea1989NIMB,OShea1990LINAC,Nunz1990BEAR}, and its measured beam agreed
with \code{parmteq}~\cite{OShea1989PAC}. No published per-cell vane parameters were found. The papers on the machine cite an
unpublished design memorandum~\cite{Wangler1985}; the open literature gives the energies and modulation at the section ends~\cite{LA11295}, the cell count, mean
aperture and focusing strength~\cite{Staples1990}, and a nonuniform transverse tip
radius~\cite{Schrage1988LINAC,Schrage1989NIMB}. The study therefore takes its targets from the published specifications, without a per-cell vane design. The design is independent, not a reconstruction.

\begin{table*}[t]
\centering
\caption{\label{tab:spec}Published parameters~\cite{Schrage1988LINAC,Schrage1989NIMB,Staples1990}, how this study uses them, and the final design.
 Peak surface field: the design target
of \cref{eq:rule}, then the highest value that \code{elmer} finite elements give on any cell. Accelerated fraction:
\code{parmteq} at 30\,mA, with a waterbag beam, a square aperture and a space-charge mesh covering the whole bunch (\cref{sec:mesh}).}
\smallskip
\begin{tabular}{@{}lll@{\hspace{1.5em}}l@{}}
\toprule
 & published & use & this design \\
\midrule
particle, frequency & \Hm, 425\,MHz & imposed & same \\
injection / output energy & 0.03 / 1.00\,MeV & imposed & same \\
end of buncher: $W$, $\phi_s$ & 0.19\,MeV, $-40\degree$ & imposed & same \\
final $\phi_s$ & $-34\degree$ & imposed & same \\
intervane voltage $V_0$ & 44\,kV & imposed & same \\
peak surface field & 37.3\,MV/m & imposed limit & 36.5 / 36.6\,MV/m \\
minimum aperture $a$ & 1.20\,mm & bound ($\ge$) & 1.20\,mm \\
final (exit) aperture $a$ & 1.20\,mm & bound ($\ge$) & 1.20\,mm \\
length & 1.00\,m & imposed & 1.00\,m \\
number of cells ($\beta\lambda/2$) & 154~\cite{Staples1990} & comparison & 151 \\
mean aperture $r_0$ & 1.71\,mm~\cite{Staples1990} & comparison & 1.66--2.06\,mm (body) \\
focusing strength $B$ & 9~\cite{Staples1990} & comparison & 5.5--8.5 (\cref{eq:B}, \cref{tab:design}) \\
beam current & 30\,mA & objective & 30\,mA \\
injected $(\alpha,\beta)$, $x$ / $y$ & not published & set by the design & (1.98, 2.44\,cm/rad) / (1.67, 2.14\,cm/rad) \\
transmission (design) & 87\,\% & reference only & 89.3\,\% (88.8\,\% accelerated) \\
injected emittance & 0.07 / 0.14\,\textmu m~\cite{OShea1990LINAC} & comparison (\cref{sec:sens}) & 0.1 / 0.1\,\textmu m \\
output emittance (design) & 0.1\,\textmu m & injected value & 0.11 / 0.10\,\textmu m ($x$/$y$) \\
output emittance (measured) & 0.14\,\textmu m, 25\,mA~\cite{OShea1989PAC} & comparison & \\
\bottomrule
\end{tabular}
\end{table*}

RFQ beam dynamics has been optimized before~\cite{Koser2022,Ge2026}, and coding agents and language models have entered
accelerator research~\cite{Hellert2026commissioning,Kaiser2025SciAdv}. None of these studies addresses RFQ vane design.

\subsection{Scope and outline}

\begin{figure*}[tbp]
\centering
\includegraphics{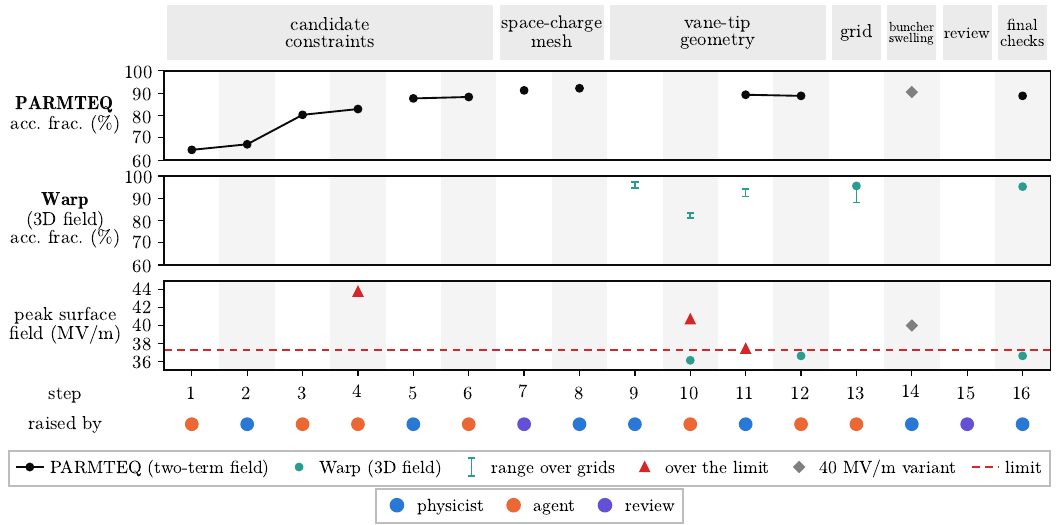}
\caption{\label{fig:history}The design history of \cref{tab:episodes}, with each value as recorded at the time. Steps 1--8 shaped the design; the intermediate design they reached failed the checks of steps 9--10; steps 11--12 corrected it into the final design, and steps 13--16 examined it. Top: accelerated
fraction at 30\,mA in \code{parmteq}, in the two-term field with a square aperture. The line breaks where the scoring changed; values across a break should not be
compared. Middle: the same fraction in \code{warp}, in the computed 3D field with loss on the vanes, so its values differ from \code{parmteq}'s. Bars: range over the grids tried, not statistical
errors. Dots are single calculations: the finest grid at step 13, and the final tracking at step 16 (\cref{sec:relax3d}). Bottom: peak surface
field from \code{elmer} finite elements, or from the estimate at steps 4 and 14. At step 10, the \code{warp} bar and the field point within the limit are the $0.6\,r_0$ tip; the point over the limit is the $r_0$ tip. Grey: the 40\,MV/m variant of step 14.
Bottom row: who raised each step; a review was written by the agent at the physicist's request.}
\end{figure*}

The study designs the vanes for the specified beam and intervane voltage, and assesses their beam dynamics and fields. The RF resonator, its RF systems and the vane ends are outside its scope. \Cref{sec:problem,sec:method} state the problem, the codes and the method. \Cref{sec:development} follows the design through its history (\cref{fig:history}): the checks that shaped it, an intermediate design that failed one of them, and the correction that gave the final design. \Cref{sec:results} assesses the final design.

\section{The design problem}
\label{sec:problem}

\subsection{Specification and injected beam}
\label{sec:spec}

The 1.00\,m vanes are only 1.42 RF wavelengths long ($\lambda=70.5$\,cm), so the beam must be bunched faster than the Los Alamos gentle-buncher rules allow~\cite{Staples1990}, and at low energy, where
space charge is strongest. Applied literally, with constant small-oscillation wavelength and bunch length, those rules give vanes 2.49\,m long (\cref{sec:development}, step~15). A cell is half a modulation period, about $\beta\lambda/2$~\cite{KT1970}. The published cell count may leave out the matcher and exit transition, so the counts in \cref{tab:spec} compare only roughly.

Of the injected beam, only the emittance is published: 0.007 and 0.014$\pi$\,cm\,mrad rms in $x$ and $y$~\cite{OShea1990LINAC}. These values were found after the design was finished; the design is tested with them in \cref{sec:sens}. This study takes the ion, the 30\,keV energy and the 30\,mA current from the specification~\cite{Schrage1989NIMB}, and assumes the rest: a continuous beam, uniform in RF phase, with a 10\,eV rms energy spread and a 4D waterbag transverse distribution, \code{parmteq}'s standard~\cite{RFQcodes}. The published design output emittance, $0.01\pi$\,cm\,mrad rms, is taken as normalized and given to each plane at injection. The $\pi$ is part of the unit label, not a multiplier, so $\varepsilon_{n,\rm rms}=0.01$\,cm\,mrad $=0.1$\,\textmu m. Emittances here are in \textmu m (1\,cm\,mrad = 10\,\textmu m). The Twiss parameters at the vane entrance are the zero-current match from \code{transoptr}, adjusted by two search variables (\cref{tab:params}).

Designs are scored by the \emph{accelerated} fraction: the fraction of injected particles that leave within $\pm5\,\%$ of 1\,MeV. The transmitted fraction also counts particles that reach the exit unaccelerated. For the final design the two differ by about half a percentage point, and widening the window to $\pm50\,\%$ changes the accelerated fraction by less than 0.3 percentage point. The specification gives only a design transmission of 87\,\%, computed for an unpublished beam and geometry, without saying whether it counts unaccelerated particles. It is therefore a reference value: the design is comparable to the original, not shown to be better.

\begin{table}[!h]
\centering
\caption{\label{tab:params}The variables the search adjusted, with their values in the final design. Lengths are in cells.
$u$ is the fraction of the total energy gain, $(W-W_{\rm in})/(W_{\rm out}-W_{\rm in})$. ``Matched'' means matched to the
RFQ at zero current. A ramp longer than the vanes is cut at their end.}
\smallskip
\begin{tabular}{@{}llr@{}}
\toprule
variable & meaning & value \\
\midrule
\multicolumn{3}{@{}c@{}}{\emph{geometry and phase (11)}}\\
$x_{\rm rm}$ & radial-matcher length & 5.47 \\
$B_0/B$ & entrance / body focusing & 0.0490 \\
$m_1$ & buncher $m$ target (not reached) & 2.263 \\
$w_m$ & length of the buncher $m$ ramp & 260.4 \\
$p_m$ & its shape exponent & 0.743 \\
$u_\phi$ & $u$ where $\phi_s$ reaches $-34\degree$ & 0.605 \\
$u_m$ & $u$ at the end of the accelerator $m$ ramp & 0.912 \\
$\phi_{\rm sh}$ & $|\phi_s|$ at the end of the shaper ramp & $51.4\degree$ \\
$w_{\rm sh}$ & shaper length & 81.2 \\
$p_{\rm sh}$ & shape exponent of the shaper & 1.861 \\
$q$ & buncher phase exponent & 1.920 \\
\multicolumn{3}{@{}c@{}}{\emph{injected-beam matching (2)}}\\
$f_\beta$ & injected / matched $\beta$ & 1.232 \\
$\Delta\alpha$ & injected $-$ matched $\alpha$ & 0.459 \\
\bottomrule
\end{tabular}
\end{table}

\subsection{Simulation codes}
\label{sec:codes}

All four beam codes use the two-term (Kapchinsky--Teplyakov) potential~\cite{KT1970},
\begin{gather}
\Phi=\frac{V_0}{2}\left[A_{01}\,(x^2-y^2)+A_{10}\,I_0(kr)\cos\psi\right]\sin(\omega t+\phi),
\label{eq:potential}\\
A_{10}=\frac{m^2-1}{m^2I_0(ka)+I_0(mka)},\qquad A_{01}=\frac{1-A_{10}I_0(ka)}{a^2},\notag
\end{gather}
with $A_{01}$ the focusing coefficient, $A_{10}$ the acceleration efficiency, $a$ the aperture, $m$ the modulation, and the spatial phase $\psi(s)=\int_0^s k(\zeta)\,d\zeta$~\cite{Shelbaya2019PRAB}, where $s$ is the distance
along the machine and $k$ the wave number. A cell spans
$\Delta\psi=\pi$. \code{transoptr}, \code{warp}
and \code{ibsimu} read the design as one table of $(s, A_{01}, A_{10}, k)$; \code{parmteq} reads one set of parameters per cell, the smooth design's values at the end of each cell, as in Ref.~\cite{Shelbaya2019PRAB}.

\code{parmteq}~\cite{Crandall1988} scores the designs, with its \code{scheff} space-charge
routine~\cite{RFQcodes}. It removes a particle when $|x|$ or $|y|$ exceeds the
cell's minimum aperture, a square boundary, or when the particle falls more than
$3\pi$ behind the synchronous phase $\phi_s$. The 3D particle-in-cell code \code{warp}~\cite{Warp} and the ion-source code \code{ibsimu}~\cite{Kalvas2010}, with its RFQ extension~\cite{IbsimuRepo}, track the same particles with 3D space charge in the two-term field; \code{ibsimu} removes particles on the vane surfaces, the $\pm V_0/2$ equipotentials of \cref{eq:potential} at peak RF voltage. \code{warp} also tracks them in the computed 3D field of the vanes. \code{transoptr}~\cite{Shelbaya2019PRAB} is a linear envelope code; it gives the matched injected beam.

Two solvers compute the field of the vanes themselves, which the two-term potential only
approximates. \code{relax3d}~\cite{Louis1970,Houtman1992} is a finite-difference Laplace solver developed at
TRIUMF; its grid step is written $h\approx a/N$. Its source code is held at TRIUMF, and the scripts that build and run it are public~\cite{Relax3dRepo}. \code{elmer}~\cite{Elmer}, with boundary-conforming finite elements on \code{gmsh} meshes, gives the peak surface field and checks the
\code{relax3d} field.

\section{Design method}
\label{sec:method}

\subsection{Working with the agent}
\label{sec:workflow}

The coding agent (Claude Code with
the model Claude Opus 5.5~\cite{ClaudeCode}) worked in a terminal on the physicist's
workstation and git repository. It wrote and ran the Python code for the procedure, the search and the analysis, ran the
simulation codes, and read their output; the physicist inspected the scripts. The agent read the papers that had shaped the physicist's understanding of RFQs: Staples~\cite{Staples1990}, Wangler~\cite{Wangler2008}, and the papers on the RFQ of TRIUMF's ISAC facility by Koscielniak, Laxdal, Root, Baartman and
co-workers~\cite{Koscielniak1996ISAC}. The agent's only design method was the published Los Alamos procedure.

The physicist had not used the LAACG design programs, or any other procedure that turns a high-level RFQ specification into a vane modulation. He set the goals and constraints, reviewed the code and results, and decided what to pursue. The language model does not score designs: \code{parmteq} does. The physicist also used a second language model, GPT-6 (OpenAI), to adversarially check the agent's work.

\subsection{Parameterization}

The search does not set the parameters of each of the 151 cells. The modulation $m$ and the synchronous phase $\phi_s$ are smooth
functions of a continuous cell index $\xi$, with $\psi=\pi\xi$, shaped by the eleven geometry and phase variables of \cref{tab:params}. The radial matcher has $m=1$ and focusing rising from the entrance. In the shaper and gentle buncher, $\phi_s$ leaves $-90\degree$ and $m$ grows. In the accelerator, $\phi_s$ goes from $-40\degree$ to
$-34\degree$~\cite{Schrage1989NIMB}. A two-cell exit transition ends the vanes. In the buncher, $|\phi_s|=40\degree\,(\beta_1/\beta)^q$, with $\beta_1$ the velocity at
0.19\,MeV, where the published phase is $-40\degree$~\cite{Schrage1989NIMB}; $q=1$ approximates the Los Alamos condition of constant bunch length~\cite{Staples1990}. A shaper ramp takes
$|\phi_s|$ from $90\degree$ to $\phi_{\rm sh}$, and the smaller of the two phases applies. Every candidate's buncher therefore ends at the published 0.19\,MeV and $-40\degree$.

The rest follows. The energy gain is $dW/d\xi=(\pi/4)QV_0A_{10}\cos\phi_s$, with $Q$ the charge state, and $k$ follows from the synchronous particle. In each cell the aperture $a$ is solved so that the cell meets the peak-field rule below, with a smooth floor at the published minimum of 1.20\,mm. This minimum is read as a bound; the final design's smallest aperture equals it. The final modulation is solved so that the vanes are exactly 1.00\,m long.

\emph{Peak field.} A higher surface field risks sparking between the vanes. Each cell's mean radius $r_0=1/\sqrt{A_{01}}$ is made as small as the rule
\begin{equation}
E_s=\kappa(m)\,f(m,ka)\,V_0/r_0\le E_d
\label{eq:rule}
\end{equation}
allows, with $E_s$ the peak surface field and $E_d$ the design limit. The factor $f$ is the maximum of $|E|$ along the two-term vane tip over one modulation period, in units of $V_0/r_0$. The factor $\kappa$
is the enhancement by the transverse tip shape~\cite{Crandall1983LA9695}, for the tip of the 3D field
calculations: a circle of radius $r_0$ on a stem of width $2r_0$, with its nearest
point on the two-term equipotential. From \code{elmer} finite elements on slices of the intermediate design's vanes, $\kappa(m)$ falls from 1.42 near $m=1.2$ to 1.16 at $m=2$. The vane ends are not
designed. A square-cut end has a field singularity at its edges; rolling the last few millimetres of each
tip away from the axis should keep the exit end below the limit.

\emph{Constraints.} A candidate that cannot be built at 1.00\,m, whose modulation
exceeds 3, whose $r_0$ changes by more than 1\,\% from cell to cell in the body, or whose beam has no
periodic transverse solution after the matcher is not tracked. It scores worse than every
valid design, and worse the more it breaks the constraint, so it can never outrank a valid design.

\subsection{Search}

Differential evolution~\cite{StornPrice1997} minimized $1-f_{\rm acc}$, with $f_{\rm acc}$ the accelerated fraction in \code{parmteq} at
30\,mA, for 4000--6000 particles sampled from the injected beam. Within a search every candidate saw
the same particles; new samples then tested the result. A generation held 6 to 12 candidates per variable, for 20 to 50 generations. A stalled search was restarted in a smaller region around its best. The searches up to step 8 took 9\,hours on four
cores, and the search of step 11 took 4.9\,hours.

\section{Design history}
\label{sec:development}

Sixteen steps changed the design or the way it was judged
(\cref{fig:history,tab:episodes}). Each began with a question or a finding, from the
physicist, the agent or a review, and ended in a decision. Each search started from the previous best, and many candidates were rejected along the way. The intermediate design reached at step 8 failed in the computed field of its vanes (\cref{sec:firstdesign}) and was corrected into the final design.

The physicist's early requests were general (steps 2 and 5). His specialist input came later: a second, open-source space-charge code (step 8), tracking in the computed field (step 9), one vane tip for both field and beam (step 11), and the questions on the buncher envelope and grid convergence (steps 14 and 16).

\begin{table*}[tbp]
\caption{\label{tab:episodes}The steps of the design history, reconstructed from the archived record. Each row gives the question
or finding that started a step, who raised it, and its result and decision. The sixteen steps took 15 days. Values as in
\cref{fig:history}.}
\begin{ruledtabular}
\renewcommand{\arraystretch}{1.05}
\begin{tabular}{rp{0.08\textwidth}p{0.35\textwidth}p{0.47\textwidth}}
step & \raggedright raised by & \raggedright question or finding & \raggedright result and decision \tabularnewline
\hline
1 & \raggedright agent & \raggedright Designs were ranked at zero current, but the 30\,mA beam is space-charge dominated. & \raggedright At 30\,mA in \code{parmteq} the best design accelerated 64.6\,\%. \tabularnewline
2 & \raggedright physicist & \raggedright Push toward the published 87\,\%. & \raggedright Objective: the \code{parmteq} accelerated fraction at 30\,mA. Best design 76.4\,\%, with a 20\,\% focusing drop; $r_0$ changes capped at 1\,\% per cell. \tabularnewline
3 & \raggedright agent & \raggedright How should the buncher be shaped? & \raggedright Constant bunch length through the buncher: 80.3\,\%. \tabularnewline
4 & \raggedright agent & \raggedright The peak-field estimate ignored the modulation; one design reached 43.8\,MV/m. & \raggedright Factor $f$ added (\cref{eq:rule}); 37.3\,MV/m held on every cell. Best design 82.9\,\%. \tabularnewline
5 & \raggedright physicist & \raggedright Question every assumption: the searches had stalled near 82\,\% accelerated. & \raggedright A 4D waterbag, \code{parmteq}'s RFQ standard, gave 87.7\,\% against 82.8\,\% for a Gaussian. Waterbag adopted; two matching variables added. \tabularnewline
6 & \raggedright agent & \raggedright A design scored 89.8\,\% on the particles of its search. & \raggedright 88.3\,\% on four new samples: the search had partly fitted its own particles. New samples used from then on. \tabularnewline
7 & \raggedright review & \raggedright The result rested on one code, and on a coarse \code{scheff} mesh, the finest its arrays allowed. & \raggedright Enlarged arrays, finer mesh over the same region: 92.1 to 91.3\,\%. The searches had partly exploited the coarse mesh. \tabularnewline
8 & \raggedright physicist & \raggedright Check with a second space-charge code, open source and free to use. & \raggedright \code{warp} showed that the \code{scheff} mesh omitted the charge of uncaptured particles. Full-bunch mesh: 92.2\,\%. \tabularnewline
9 & \raggedright physicist & \raggedright Track the 30\,mA beam in the computed (\code{relax3d}) field of the smooth vanes. & \raggedright \code{warp}, $r_0$ tips, loss on the vanes: 95--97\,\% (two-term field: 97.5\,\%; \code{parmteq}'s 92.2\,\% uses a square aperture). The estimate had assumed $0.6\,r_0$ tips: an error. \tabularnewline
10 & \raggedright agent & \raggedright Does the design work with the $0.6\,r_0$ tips? & \raggedright Within the limit (36.1\,MV/m), but only 81--83\,\% accelerated. The $r_0$ tips reached 40.7\,MV/m, 9\,\% over. \tabularnewline
11 & \raggedright physicist & \raggedright Use one vane tip for both peak field and tracking. The physicist and the agent agreed on the $r_0$ tip. & \raggedright The agent proposed \cref{eq:rule}, with $\kappa(m)$ from \code{elmer}. New search: 89.3\,\% in \code{parmteq}, 37.4\,MV/m in \code{elmer}. \tabularnewline
12 & \raggedright agent & \raggedright The field sat at the 37.3\,MV/m limit, with no voltage margin. & \raggedright 36.5\,MV/m target (2\,\% margin), agreed by the physicist. Final design: 88.8\,\%, 36.6\,MV/m. \tabularnewline
13 & \raggedright agent & \raggedright On the $a/12$ grid the \code{relax3d} result dropped; the physicist attributed it to the field margin. & \raggedright On the $a/30$ grid: 95.5\,\%. The $a/12$ grid had not converged. \tabularnewline
14 & \raggedright physicist & \raggedright Can the swelling of the 30\,mA envelope in the buncher be removed, or is it a Liouvillian consequence in 6D of the short buncher? & \raggedright Injection changes did little; vane changes cost emittance or beam. Design kept; a 40\,MV/m variant not pursued. \tabularnewline
15 & \raggedright review & \raggedright Is the 3D buncher field right? How do the Los Alamos rules, applied literally, compare? & \raggedright From 10\,cm on, \code{elmer} matched the $a/30$ axis field within 3\,\%. The agent found that a design built from the literal rules, without the search, needs 2.49\,m total vane length. \tabularnewline
16 & \raggedright physicist & \raggedright Is the 3D field converged in its grid, and do the codes agree? & \raggedright Finer grids change the accelerated fraction by 0.6 percentage point or less. Electrode rule of \cref{eq:electrode}~\cite{Baartman2019BN}: within 0.15\,\% of \code{elmer}. Codes agree with space charge every 5 steps. Final 3D tracking: 95.2\,\%. \tabularnewline
\end{tabular}
\end{ruledtabular}
\end{table*}

\subsection{Constraints, injected beam and mesh (steps 1--8)}
\label{sec:constraints}

After the objective was fixed in step 2, the early steps, mostly from the agent, added constraints as checks failed: a cap on the change of $r_0$, the modulation in the peak-field estimate, and re-evaluation on new particle samples.

When the searches stalled near 82\,\% accelerated, the physicist asked the agent
to question every assumption. Changed one at a time, the injected beam mattered most. The searches had assumed a transversely Gaussian beam, whose tails carried most of the 30\,mA losses. On the three designs computed with both, the 4D waterbag gained 4.5 to 5.5 percentage points, a nearly constant offset, so the ranking held. The waterbag was adopted. This raised the reported number, not the realism: a real source beam is
neither, and its tails decide the loss. In the computed field of the vanes, a Gaussian beam costs only one point more (\cref{sec:sens}). The same pass showed that the zero-current match is not the best at 30\,mA, and two matching variables were added.

\label{sec:mesh}A review then found that the 30\,mA results rested on one code, and on the largest \code{scheff} mesh its arrays allowed (step 7). That mesh, sized to the separatrix, omitted the charge of uncaptured particles, which fill most of the RF period in the buncher; \code{warp} showed this (step 8). \code{scheff}'s arrays were enlarged to allow a
\emph{full-bunch mesh}: 20 radial intervals of 0.1\,mm, four neighbouring bunches, and 80 longitudinal
intervals spanning at least 0.8\,cm. A later check with larger arrays found the result converged to about 0.3 percentage point. The mesh changed the values but not the ranking (\cref{tab:mesh}). On this mesh the intermediate design accelerated 92.2\,\%.

\begin{table}[tb]
\centering
\caption{\label{tab:mesh}Accelerated fraction at
30\,mA (\%) in \code{parmteq}, with the mesh used in the searches (sized to the separatrix) and with a mesh covering the
whole bunch. The same $3\times19\,000$ waterbag particles are used in every row, to reduce sampling noise when comparing designs; values in the text come from other samples and differ by up to 0.1 point.}
\smallskip
\begin{tabular}{@{}lccc@{}}
\toprule
design & separatrix & bunch & change \\
\midrule
intermediate, $\kappa=1.30$ & 92.0 & 92.3 & $+0.3$ \\
intermediate's variables, \cref{eq:rule} & 81.7 & 82.4 & $+0.7$ \\
search's best, 37.3\,MV/m & 88.7 & 89.3 & $+0.6$ \\
\textbf{final}, 36.5\,MV/m & \textbf{87.4} & \textbf{88.9} & $+1.5$ \\
\bottomrule
\end{tabular}
\end{table}

\subsection{The vane-tip error (steps 9--10)}
\label{sec:firstdesign}

The intermediate design's peak-field estimate assumed $\kappa=1.30$, for a circular tip of radius $0.6\,r_0$. The agent had chosen this tip in step 4, as the radius of lowest $\kappa$ in a 2D field solve; it was neither specified nor taken from the literature. In step 9 the physicist asked for 30\,mA tracking in the \code{relax3d} field of the vanes, with loss on their surface. That field had been computed for $r_0$ tips: the design was tracked with one
tip and held to the published limit with another. The agent proposed two tests, which the physicist helped refine (step 10): the peak field of each tip by finite elements, and
tracking in the $0.6\,r_0$ tip's field. Commercial RF software was prohibitive for this study, so the physicist asked
for an open-source finite-element solver; the agent recommended \code{gmsh} and \code{elmer}.

Neither tip gives a valid design (\cref{tab:firstdesign}). The $0.6\,r_0$ tip stays within the limit, but delivers about 20\,\% less accelerating field than the two-term value in the buncher and 8\,\% less in the accelerator, so part of the beam is never captured. The $r_0$ tip keeps the beam, but its peak field is 9\,\% over the limit. These first results used coarse buncher grids, which can shift the accelerated fraction by about 7 percentage points (step 13). Repeated on the finer grids, the tracking led to the same conclusion (\cref{tab:firstdesign}, ``later check'').

\begin{table*}[tb]
\centering
\caption{\label{tab:firstdesign}Peak surface field and 3D tracking for the intermediate design with two tip radii, the best design of the
new search, and the final design. $E_s$: the highest surface field from \code{elmer} finite elements, on every cell for the final design and on sampled slices for the others.
Tracking columns: accelerated fraction (\%) in \code{warp}, with loss on the vanes: the two-term vane surface in the two-term column, the modelled vanes in the 3D columns. Space charge is re-solved every 20 tracking steps; re-solved every 5 steps, the final design gives 96.8\,\% in the two-term field (\cref{sec:warp}). ``Refined'': the finer grids and the 5-step check described in the text.}
\smallskip
\begin{tabular}{@{}llcccccccccc@{}}
\toprule
 & & & two-term & \multicolumn{4}{c}{3D, 0\,mA} & \multicolumn{4}{c}{3D, 30\,mA} \\
\cmidrule(lr){5-8}\cmidrule(l){9-12}
design & tip & $E_s$ [MV/m] & 30\,mA & $a/8$ & $a/12$ & $a/30$ & refined & $a/8$ & $a/12$ & $a/30$ & refined \\
\midrule
intermediate & $0.6\,r_0$ & 36.1 & 97.5 & 84.3 & 90.0 & -- & -- & 81.1 & 83.3 & -- & -- \\
intermediate & $r_0$ & 40.7 & 97.5 & 97.3 & 97.5 & -- & -- & 97.2 & 94.6 & -- & -- \\
intermediate, later check & $0.6\,r_0$ & 36.1 & -- & -- & -- & -- & 89.5 & -- & -- & -- & 83.8 \\
intermediate, later check & $r_0$ & 40.7 & -- & -- & -- & -- & 96.8 & -- & -- & -- & 96.0 \\
search's best & $r_0$ & 37.4 & 96.1 & 92.2 & 95.1 & 96.0 & -- & 90.8 & 94.1 & 93.6 & -- \\
final (2\,\% margin) & $r_0$ & 36.6 & 96.2 & 96.3 & 98.6 & 96.2 & -- & 91.3 & 88.1 & 95.5 & 95.2 \\
\bottomrule
\end{tabular}
\end{table*}

\subsection{The final design (steps 11--12)}

The physicist asked for a design whose peak-field estimate and tracking assume the same tip, and the physicist and the agent agreed on the $r_0$ tip (step 11). The agent proposed \cref{eq:rule}, with $\kappa(m)$ for that tip; designs built under it open the aperture where needed to meet the limit. Tips with $\rho=r_0$, where $\rho$ is the transverse tip radius, are established: the Los Alamos SSC RFQ let $\rho/r_0$ rise from
0.75 to 1.06 along its vanes~\cite{Bhatia1991PAC}. A new search, started from the intermediate design under the published 37.3\,MV/m, found a design at the limit (37.4\,MV/m in \code{elmer}, 0.3\,\% over), with no margin: a vane-voltage error would exceed the limit above nominal or lose beam below it. The agent proposed a 2\,\% voltage margin, a 36.5\,MV/m target, and the physicist agreed (step 12). The final design is the search's best design rebuilt for this target. The lower target changes the aperture, and with it the length, so the modulation rise was solved again to keep the vanes 1.00\,m long. The margin costs less than half a percentage point of accelerated beam (\cref{tab:mesh}). Finite elements in \code{elmer} on overlapping slices covering every cell
give the final vanes a peak field of 36.6\,MV/m, 1.9\,\% below the published limit and within 3\,\% of \cref{eq:rule}.

\section{Assessment of the final design}
\label{sec:results}

In the two-term field with \code{parmteq}'s square aperture, the final design accelerates 98\,\% of the beam at zero current and 88.8\,\% at 30\,mA, and three space-charge codes agree. In the computed 3D field of its vanes, with loss on the vanes, it accelerates 95.2\,\%. These numbers differ in field, loss boundary and code, not in the design.

\begin{table*}[tbp]
\caption{\label{tab:design}Standard design quantities along the final design, for comparison with other RFQs (\cref{sec:design}). The injected beam has
$\varepsilon_{n,\rm rms}=0.1$\,\textmu m.}
\begin{ruledtabular}
\begin{tabular}{rrrrrrrrrrrr}
$s$ & $W$ & $\phi_s$ & $m$ & $a$ & $r_0$ & $B$ & $\mu_{0t}$ & $\mu_t$ & $\mathcal{A}_t$ & $\Delta W_{\rm sep}$ & $\Delta\phi_{\rm sep}$ \\
{[cm]} & [MeV] & [deg] & & [mm] & [mm] & & [deg] & [deg] & [\textmu m] & [keV] & [deg] \\
\hline
1.5 & 0.030 & $-90.0$ & 1.00 & 1.66 & 1.66 & 8.5 & 57 & 52 & 3.3 & -- & -- \\
10.0 & 0.030 & $-89.8$ & 1.03 & 1.65 & 1.68 & 8.3 & 54 & 47 & 3.1 & 9 & -- \\
20.0 & 0.050 & $-61.0$ & 1.27 & 1.54 & 1.73 & 7.8 & 42 & 29 & 2.2 & 21 & 192 \\
30.0 & 0.146 & $-51.2$ & 1.46 & 1.40 & 1.73 & 7.8 & 46 & 30 & 2.1 & 42 & 158 \\
33.7 & 0.190 & $-40.2$ & 1.51 & 1.35 & 1.72 & 7.9 & 49 & 36 & 2.0 & 36 & 123 \\
50.0 & 0.394 & $-37.3$ & 1.71 & 1.23 & 1.70 & 8.0 & 51 & 39 & 1.7 & 53 & 114 \\
75.0 & 0.715 & $-34.0$ & 2.09 & 1.20 & 1.95 & 6.1 & 38 & 27 & 1.2 & 72 & 103 \\
92.0 & 0.923 & $-34.0$ & 2.21 & 1.20 & 2.04 & 5.6 & 35 & 25 & 1.2 & 84 & 103 \\

\end{tabular}
\end{ruledtabular}
\end{table*}

\begin{table}[tb]
\centering
\caption{\label{tab:verify}The final design on a new sample of 10\,000 waterbag particles, the same in every code. Fractions in \% of the injected particles, with a statistical error of about 0.3 percentage point; emittances in \textmu m.}
\smallskip
\begin{tabular}{@{}l@{\;\;}ccccc@{}}
\toprule
 & \code{ibsimu} & \code{parmteq} & \code{parmteq} & \code{warp} & \code{ibsimu} \\
 & 0\,mA & 0\,mA & 30\,mA & 30\,mA & 30\,mA \\
\midrule
accelerated & 98.3 & 98.1 & 88.8 & 88.6 & 88.7 \\
transmitted & 99.5 & 99.3 & 89.3 & 89.7 & 89.8 \\
$\varepsilon_x$ & 0.112 & 0.116 & 0.111 & 0.105 & 0.106 \\
$\varepsilon_y$ & 0.104 & 0.105 & 0.102 & 0.103 & 0.103 \\
$\Delta W$ [keV] & 15.7 & 15.6 & 7.7 & 7.1 & 7.0 \\
$\Delta\phi$ [deg] & 11.3 & 11.2 & 12.3 & 12.2 & 12.3 \\
$\varepsilon_l$ [keV\,deg] & 176 & 174 & 94.0 & 86.4 & 86.5 \\
\bottomrule
\end{tabular}
\end{table}

\subsection{Design quantities}
\label{sec:design}

\begin{figure*}[tb]
\centering
\includegraphics{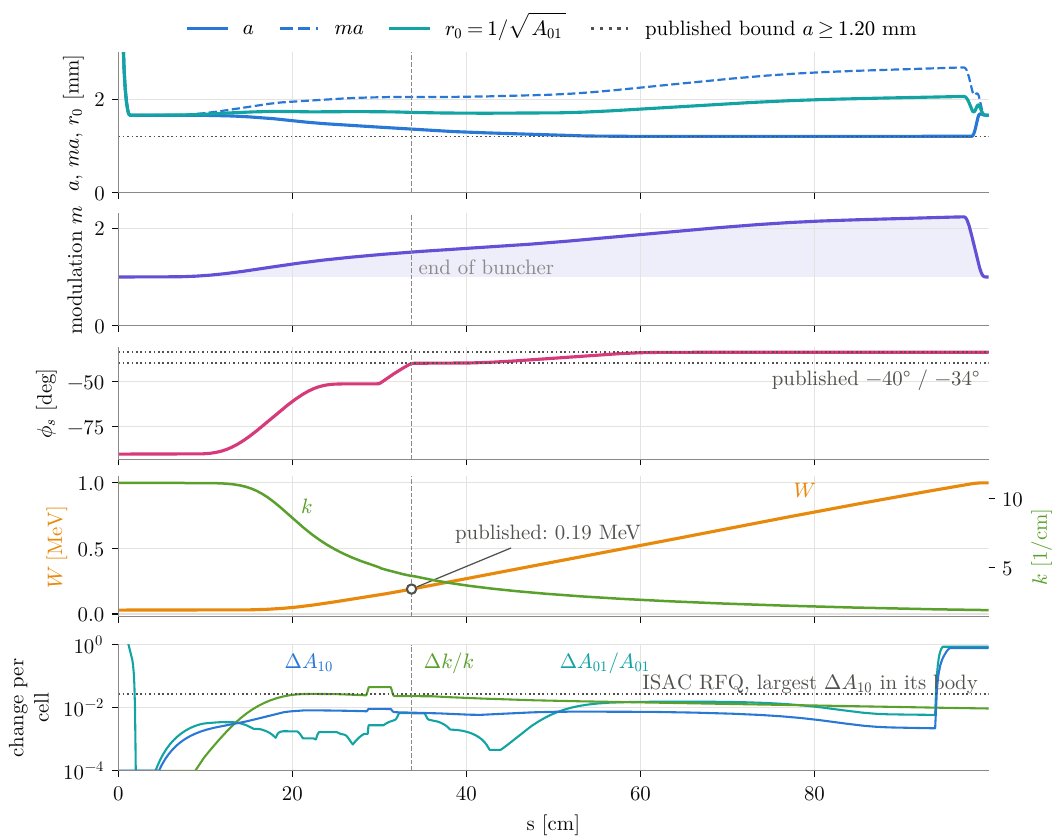}
\caption{\label{fig:schedules}The final design along the vanes. From top: aperture $a$, largest tip distance $ma$, and mean radius
$r_0$; modulation $m$; synchronous phase $\phi_s$; energy $W$ and wave number $k$; and how fast $A_{10}$, $k$ and $A_{01}$
change per cell, the largest value within four cells. Grey, dotted: published values, and for comparison the fastest change of $A_{10}$ in
the body of the ISAC RFQ, an operating machine. Dashed: end of the buncher.}
\end{figure*}

\begin{figure*}[p]
\centering
\includegraphics{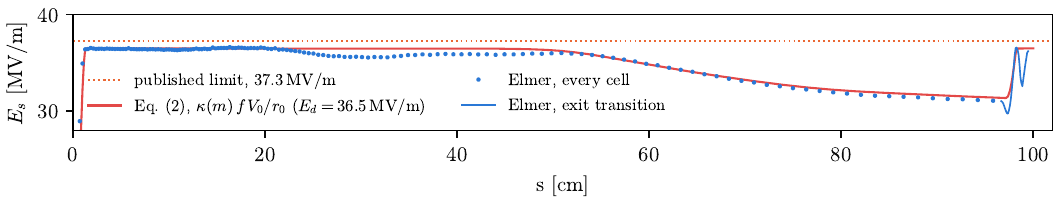}
\caption{\label{fig:peakfield}Peak surface field along the final design. Red line:
\cref{eq:rule} per cell. Dots: \code{elmer} finite elements, the highest value on each cell. From about 50\,cm the aperture approaches its 1.20\,mm bound, which then sets it, and the field falls below the target. Line at the exit:
the exit transition. The square-cut vane end is not designed and not shown.}
\vspace{0.1em}
\includegraphics[width=\textwidth]{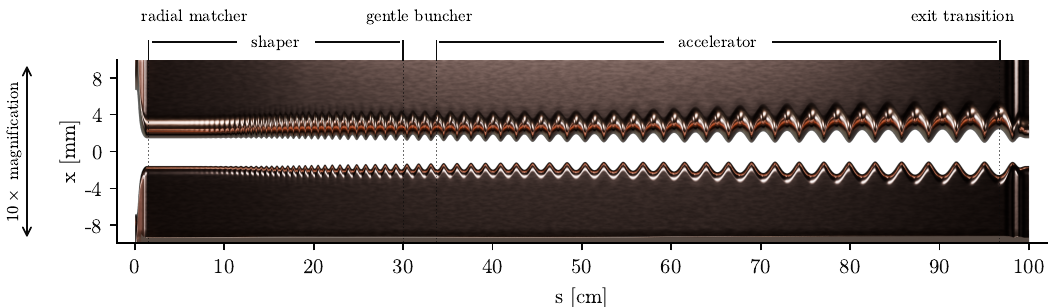}
\caption{\label{fig:renders}The two horizontal vanes of the final design over their full length, rendered in Blender
from the vane shape used in the 3D field calculation. The transverse scale
is stretched tenfold so the modulation shows; the vertical axis gives the true position $x$ of the tips. Dotted: section boundaries. }
\vspace{0.1em}
\includegraphics[width=0.93\textwidth]{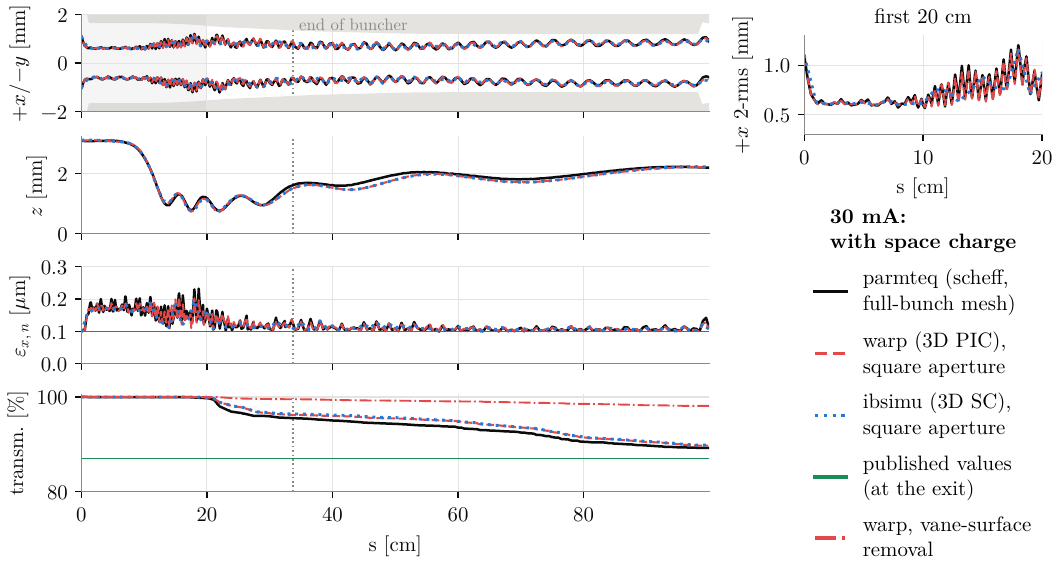}
\caption{\label{fig:envelopes30}The beam along the final design at 30\,mA in the two-term field. Panels: 2-rms size in $x$ (positive) and $y$ (negative) with the aperture (grey); bunch length; normalized rms $x$ emittance; transmission. Sizes and emittance are over
the accelerated particles, transmission over all injected particles. Solid: \code{parmteq}; dashed: \code{warp}; dotted:
\code{ibsimu}; all three remove particles at \code{parmteq}'s square aperture. Dash-dotted: \code{warp} with loss on the
vane surface. Inset: $x$ over the first 20\,cm. Green: published output emittance and design transmission, known only at the exit. Vertical dotted line: end of the buncher.}
\end{figure*}

\Cref{fig:schedules} shows the design along the vanes, \cref{fig:peakfield} its peak field, which holds the target until the aperture reaches its bound near 50\,cm, and \cref{fig:renders} the vanes themselves. \Cref{tab:design} gives standard design quantities: the focusing strength and the normalized transverse acceptance,
\begin{align}
B&=\frac{QV_0}{Mc^2}\lambda^2A_{01},\label{eq:B}\\
\mathcal{A}_t&=\frac{a^2\beta\gamma}{\hat\beta},\label{eq:At}
\end{align}
with $M$ the ion mass, $\beta$ and $\gamma$ the relativistic factors, and $\hat\beta$ the largest Twiss $\beta$ function over an RF period; the half-height $\Delta W_{\rm sep}$ and phase length $\Delta\phi_{\rm sep}$ of the separatrix;
and the transverse phase advance per RF period at zero current, $\mu_{0t}$, and at 30\,mA, $\mu_t$. From 20\,cm on, $\mu_t$ is 24 to 35\,\% below $\mu_{0t}$, a strong space-charge effect.

Most of the bunching happens in the shaper, which holds $\phi_s$ near $-90\degree$ for the first 10\,cm; the buncher phase takes over only in the last few centimetres of the buncher. The falling $\kappa(m)$ of the
$r_0$ tip allows more modulation toward the exit, where $a$ sits on its 1.20\,mm bound. The design reaches $m=1.51$ at the end of the buncher and 2.23 in the accelerator; the original reached 1.78 and 2.28~\cite{LA11295}. The mean radius $r_0$ varies by about 24\,\% along the body. In 2D \code{elmer} solutions of the unmodulated cross-section this lowers the capacitance per unit length by 4.5 to 6.5\,\%, which the resonator or the tip shape could compensate~\cite{Bhatia1991PAC}.

\emph{Adiabaticity.} Applying \cref{eq:potential} cell by
cell assumes slowly varying cells. Away from three cells at each end of the body, and from the short
buncher at 30 to 34\,cm, the design's cells change no faster than those of an operating machine, the ISAC RFQ~\cite{Shelbaya2019PRAB} (\cref{fig:schedules}, bottom). The 3D field of \cref{sec:relax3d} includes the higher-order effects, brought in mostly by the tip shape, and by fast changes.

\subsection{Tracking in the two-term potential}
\label{sec:warp}

\begin{figure*}[tb]
\centering
\includegraphics{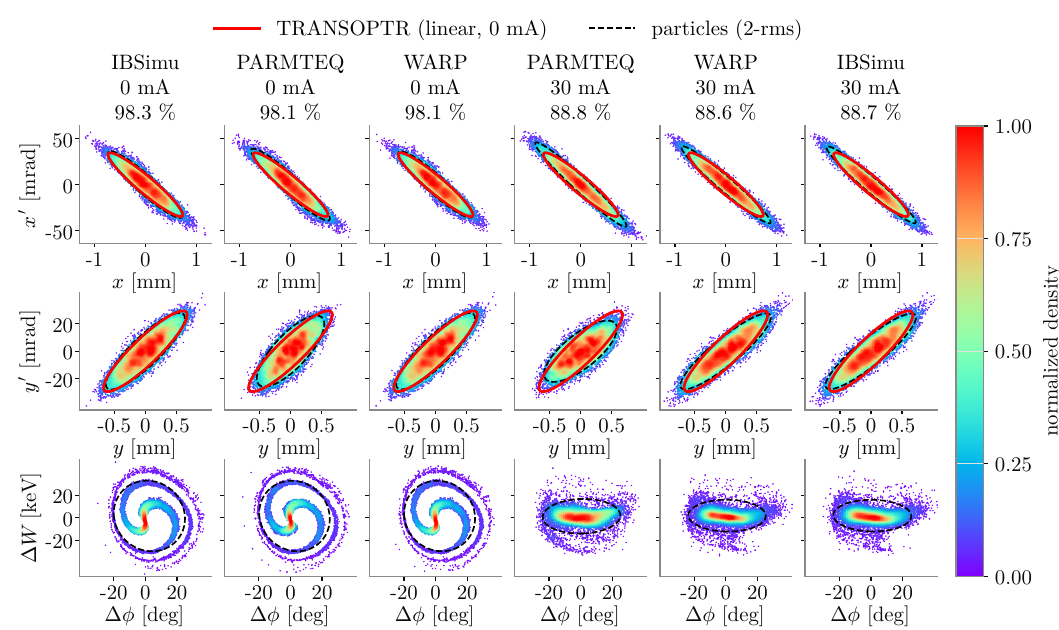}
\caption{\label{fig:phase}Phase space of the beam leaving the vanes in each code, with its accelerated fraction; the injected particles are the same in every code. Points: accelerated particles, coloured by density. Dashed: their 2-rms ellipse.
Red: the linear envelope of \code{transoptr} at zero current, from the same injected beam, drawn in the transverse planes for reference; it is not drawn longitudinally, where the bunch is far from linear. Panels in a row share axes.
 $\Delta\phi$ is measured from the centre of each bunch.}
\end{figure*}

\Cref{tab:verify} and \cref{fig:envelopes30,fig:phase} track a new sample of 10\,000 particles in the two-term potential, at 0 and 30\,mA. At zero current \code{parmteq} and \code{ibsimu} agree on every exit quantity, the transverse exit distributions lie on the \code{transoptr} ellipse, and \code{transoptr} reproduces the output energy. At 30\,mA the three space-charge codes agree transversely, and within about 10\,\% longitudinally, once \code{warp} and \code{ibsimu} re-solve space charge every 5 time steps. \code{scheff} uses charged rings and a few neighbouring bunches~\cite{RFQcodes}; \code{warp} and \code{ibsimu} solve the 3D Poisson equation. None of the codes includes image charges, which would add losses where the beam comes closest to the vanes, in the buncher.

Space charge does not enlarge the output emittance, and it halves the energy spread (\cref{fig:phase}): at zero current the bunch leaves filamented into a spiral, at 30\,mA as a compact core. Following the same particles through \code{parmteq} at both currents shows why: at 30\,mA the bunch forms in the shaper with less than half the longitudinal emittance. The loss boundary matters more than the code. With loss on the two-term vane surface instead of the square aperture,
\code{warp} and \code{ibsimu} both accelerate 96.8\,\%. The next subsection tracks the 3D modelled vanes.

\begin{figure}[tb]
\centering
\includegraphics{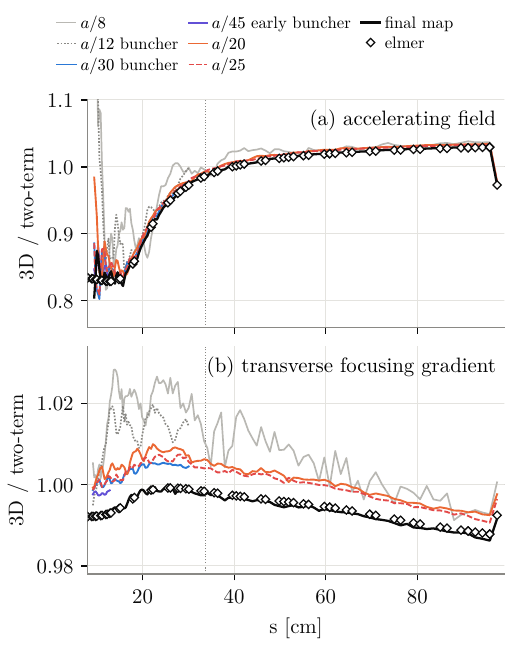}
\caption{\label{fig:femcheck}Ratio of the 3D field to the two-term field, per cell along the vane body: (a) the accelerating field on the axis, which sets the
energy gain; (b) the transverse focusing gradient. Black: the \code{relax3d} field used for all final 3D tracking. Other
lines: earlier \code{relax3d} solutions on the grids in the legend, each over the region named there or the whole body, with the half-step electrode rule ($\epsilon=1/2$ in \cref{eq:electrode})~\cite{Baartman2019BN}. Diamonds:
\code{elmer} finite elements on 32 slices, converged to 0.03\,\%. Dotted: end of the buncher. Below 9\,cm the
accelerating field is too small to compare.}
\end{figure}

\subsection{Tracking in the computed 3D field}
\label{sec:relax3d}

\code{warp} tracked the beam through the \code{relax3d} field of the final design's $r_0$ tips, removing particles on the vanes and an assumed exit wall. \code{parmteq} cannot use this field. In \code{relax3d} the electrode surface sits on grid points, so the grid step must be small against the buncher
modulation, only 0.01--0.7\,mm. In step 13, at 30\,mA, buncher grids of $a/8$, $a/12$ and $a/30$ gave 91.3, 88.1 and
95.5\,\% (\cref{tab:firstdesign}). The physicist first read the $a/12$ drop as a cost of the field margin. The agent had started the $a/30$
grid by its own rule that the modulation depth $(m-1)a$ should span about four grid steps, and the finer grid showed a grid error. Refining the grid region by region then moved the accelerated fraction by 0.6 percentage point or less (step 16).

Convergence in the grid does not make the field correct (step 15). A finite-difference grid holds a curved electrode only at the grid nodes inside it, so the field is too weak by an error proportional to the grid step $h$. As Baartman showed for quadrupoles~\cite{Baartman2019BN}, an enlarged radius
\begin{equation}
\rho_{\rm grid}=\rho+\epsilon h
\label{eq:electrode}
\end{equation}
removes this; he found $\epsilon=1/3$ for TRIUMF's quadrupoles. The final map uses $\epsilon=0.39$, which removes the bias in two-dimensional cross sections of these tips against a boundary-conforming solution; the \code{elmer} slices were not used to choose it. The
\code{relax3d} field then matches \code{elmer} within 0.15\,\% in the accelerator (\cref{fig:femcheck}), so its departures from the two-term field are physical. The accelerating field is 10 to 20\,\% weaker
where the modulation is small, and a few percent stronger in the accelerator; the 12-pole term is
below 0.1\,\% of the quadrupole term. The vanes were not corrected for this, and the beam still leaves at 1.00\,MeV. In this field the design accelerates 95.2\,\% of the 30\,mA beam with loss on the vanes, and
90.4\,\% with the square aperture.

\subsection{Buncher swelling (step 14)}
\label{sec:matched}

The 30\,mA envelope swells where the beam bunches (\cref{fig:envelopes30}). The physicist asked whether optimization could remove it. A first search varied the injected beam with the vanes; the physicist saw that it was fitting the modulation to one injected beam, and it was cancelled. Mismatching the injected beam by 12\,\% in eight directions changed the swelling little; the vanes set it. Vane-only searches reduced it, at the cost of a larger output emittance or a lower
accelerated fraction, and were not adopted.

The physicist then asked whether the swelling is fundamental, a consequence of Liouville's theorem in so short a buncher. The agent computed the local matched size, with the tracked emittance, bunch length and space charge. The matched size grows by about a quarter in the buncher: the RF field that bunches the beam also defocuses it, and bunching raises the charge density. The tracked beam grows by more than half, because it enters the buncher below its matched size and overshoots. The physicist's explanation therefore holds in part; the rest is a mismatch oscillation. A 40\,MV/m (2.0 Kilpatrick)
variant, with a smaller mean aperture, swelled less but was not pursued.

\subsection{Sensitivity}
\label{sec:sens}

Changed one at a time in \code{parmteq} at 30\,mA, the beam's current, energy spread and injection errors each cost at most a few percentage points. The design is most sensitive to the vane voltage: it runs close to its capture threshold, so a 5\,\% drop loses about a tenth of the beam, and the surface-field limit leaves no room above. With the published injected emittances it still reaches about the published 87\,\%, and a Gaussian beam costs about 5 points more in either case. In the computed 3D field, with loss on the vanes, a Gaussian beam accelerates 94\,\%, one point below the waterbag. Machining and alignment tolerances were not studied.

\section{Conclusions}
\label{sec:conclusion}
\label{sec:limits}

A general-purpose coding agent, conducted by a physicist, designed 1.00\,m of RFQ
vanes that meet the published performance parameters of a 1988 Los Alamos RFQ. The answer to the first question is a qualified yes: the agent followed the sections of the Los Alamos procedure, but not the procedure's literal buncher rules, which would have made the vanes 2.49\,m long; the search shaped the buncher instead. The peak surface field stays below the published limit on every cell of the vane body. The design accelerates 98\,\% of the beam at zero current and 89\,\% at 30\,mA in the two-term field with \code{parmteq}'s square aperture, comparable to the published design, and three space-charge codes agree. In the computed field of its vanes it accelerates 95\,\% with loss on the vanes, and 90\,\% with the square aperture. It runs close to its capture threshold: a 5\,\% lower vane voltage costs 9 percentage points. To the author's knowledge, this is the first check of \code{ibsimu}'s RFQ space charge against established codes on a space-charge-dominated beam. The cell table of the final design is public, as a benchmark for RFQ codes. This is one study, with one physicist and one agent, and no comparison with a design made without the agent.

The second question is answered by the history. Five times, a second code, a computed field, a new particle sample or a finer grid overturned a plausible but wrong answer
(steps 6--9 and 13). Four working practices follow: reject designs that violate the physical constraints, whatever their transmission; compute the peak surface field and the beam for the same vanes; test the results that decisions rest on with an independent model; and when codes disagree, question the numerical model before the design.

The agent applied and combined published accelerator knowledge. The physicist supplied the goals, the constraints and the judgment, and kept responsibility for the design, including verification of the simulation outputs. The lesson is not that a language-model agent can design an RFQ alone, but that a physicist-guided agent can turn published design knowledge into a vane design that passes the checks described here. Physical tests of this kind may also help assess other AI output.

\section*{Data availability}
The cell table of the final design is distributed with the open-source code \code{transoptr}~\cite{TransoptrRepo}, and the RFQ extension of \code{ibsimu} used here is on TRIUMF's GitLab~\cite{IbsimuRepo}. Other data supporting this study are available from the author on reasonable request. The
\code{relax3d} build and run scripts and an exact-solution test are public under the GNU GPL version 3 or
later~\cite{Relax3dRepo}.

\section*{AI Use Disclosure}
Claude Code (Claude Opus 5.5) helped draft and revise this manuscript; the author directed it and checked every statement. Its use in the research, and that of GPT-6 (OpenAI), is in \cref{sec:workflow}.

\begin{acknowledgments}
This work was supported by the Natural Sciences and Engineering Research Council of Canada (NSERC)
under grant SAPIN-2026-00037. TRIUMF receives federal funding via a contribution agreement with the
National Research Council of Canada. The author thanks Cristhian Alfonso Valerio Lizarraga, Thomas Planche, Rick Baartman, Shane Koscielniak, Bob Laxdal, Paul Jung, Emma Ghelfi and Mina Abbaslou. TRIUMF is located on the traditional, ancestral, and unceded
territory of the Musqueam People, who for millennia have passed on their culture, history, and
traditions from one generation to the next on this site.

\end{acknowledgments}

\makeatletter
\def\bibsection{\par\begingroup\baselineskip26\p@\bib@device{\hsize}{72\p@}\endgroup\nobreak\@nobreaktrue\addvspace{19\p@}}
\makeatother
\bibliographystyle{apsrev4-2}
\bibliography{refs}

\begin{thebibliography}{38}%
\makeatletter
\providecommand \@ifxundefined [1]{%
 \@ifx{#1\undefined}
}%
\providecommand \@ifnum [1]{%
 \ifnum #1\expandafter \@firstoftwo
 \else \expandafter \@secondoftwo
 \fi
}%
\providecommand \@ifx [1]{%
 \ifx #1\expandafter \@firstoftwo
 \else \expandafter \@secondoftwo
 \fi
}%
\providecommand \natexlab [1]{#1}%
\providecommand \enquote  [1]{``#1''}%
\providecommand \bibnamefont  [1]{#1}%
\providecommand \bibfnamefont [1]{#1}%
\providecommand \citenamefont [1]{#1}%
\providecommand \href@noop [0]{\@secondoftwo}%
\providecommand \href [0]{\begingroup \@sanitize@url \@href}%
\providecommand \@href[1]{\@@startlink{#1}\@@href}%
\providecommand \@@href[1]{\endgroup#1\@@endlink}%
\providecommand \@sanitize@url [0]{\catcode `\\12\catcode `\$12\catcode
  `\&12\catcode `\#12\catcode `\^12\catcode `\_12\catcode `\%12\relax}%
\providecommand \@@startlink[1]{}%
\providecommand \@@endlink[0]{}%
\providecommand \url  [0]{\begingroup\@sanitize@url \@url }%
\providecommand \@url [1]{\endgroup\@href {#1}{\urlprefix }}%
\providecommand \urlprefix  [0]{URL }%
\providecommand \Eprint [0]{\href }%
\providecommand \doibase [0]{https://doi.org/}%
\providecommand \selectlanguage [0]{\@gobble}%
\providecommand \bibinfo  [0]{\@secondoftwo}%
\providecommand \bibfield  [0]{\@secondoftwo}%
\providecommand \translation [1]{[#1]}%
\providecommand \BibitemOpen [0]{}%
\providecommand \bibitemStop [0]{}%
\providecommand \bibitemNoStop [0]{.\EOS\space}%
\providecommand \EOS [0]{\spacefactor3000\relax}%
\providecommand \BibitemShut  [1]{\csname bibitem#1\endcsname}%
\let\auto@bib@innerbib\@empty
\bibitem [{\citenamefont {Kapchinskii}\ and\ \citenamefont
  {Teplyakov}(1970)}]{KT1970}%
  \BibitemOpen
  \bibfield  {author} {\bibinfo {author} {\bibfnamefont {I.~M.}\ \bibnamefont
  {Kapchinskii}}\ and\ \bibinfo {author} {\bibfnamefont {V.~A.}\ \bibnamefont
  {Teplyakov}},\ }\href@noop {} {\bibfield  {journal} {\bibinfo  {journal}
  {Prib. Tekh. Eksp.}\ }\textbf {\bibinfo {volume} {2}},\ \bibinfo {pages} {19}
  (\bibinfo {year} {1970})}\BibitemShut {NoStop}%
\bibitem [{\citenamefont {Wangler}(2008)}]{Wangler2008}%
  \BibitemOpen
  \bibfield  {author} {\bibinfo {author} {\bibfnamefont {T.~P.}\ \bibnamefont
  {Wangler}},\ }\href@noop {} {\emph {\bibinfo {title}
  {\href{https://doi.org/10.1002/9783527623426}{{RF} Linear Accelerators}}}},\
  \bibinfo {edition} {2nd}\ ed.\ (\bibinfo  {publisher} {Wiley-VCH},\ \bibinfo
  {address} {Weinheim},\ \bibinfo {year} {2008})\BibitemShut {NoStop}%
\bibitem [{\citenamefont {Crandall}\ \emph {et~al.}(1980)\citenamefont
  {Crandall}, \citenamefont {Stokes},\ and\ \citenamefont
  {Wangler}}]{Crandall1979}%
  \BibitemOpen
  \bibfield  {author} {\bibinfo {author} {\bibfnamefont {K.~R.}\ \bibnamefont
  {Crandall}}, \bibinfo {author} {\bibfnamefont {R.~H.}\ \bibnamefont
  {Stokes}},\ and\ \bibinfo {author} {\bibfnamefont {T.~P.}\ \bibnamefont
  {Wangler}},\ }in\ \href@noop {} {\emph {\bibinfo {booktitle} {Proc. 1979
  Linear Accelerator Conf. (Montauk, NY)}}}\ (\bibinfo {year} {1980})\ p.\
  \bibinfo {pages} {205},\ \bibinfo {note} {{BNL-51134}}\BibitemShut {NoStop}%
\bibitem [{\citenamefont {Staples}(1990)}]{Staples1990}%
  \BibitemOpen
  \bibfield  {author} {\bibinfo {author} {\bibfnamefont {J.~W.}\ \bibnamefont
  {Staples}},\ }\href@noop {} {\emph {\bibinfo {title}
  {{\href{https://doi.org/10.2172/6527337}{{RFQ}s -- an introduction}}}}},\
  \bibinfo {type} {Tech. Rep.}\ \bibinfo {number} {LBL-29472}\ (\bibinfo
  {institution} {Lawrence Berkeley Laboratory},\ \bibinfo {year}
  {1990})\BibitemShut {NoStop}%
\bibitem [{\citenamefont {Crandall}\ and\ \citenamefont
  {Wangler}(1988)}]{Crandall1988}%
  \BibitemOpen
  \bibfield  {author} {\bibinfo {author} {\bibfnamefont {K.~R.}\ \bibnamefont
  {Crandall}}\ and\ \bibinfo {author} {\bibfnamefont {T.~P.}\ \bibnamefont
  {Wangler}},\ }in\ \href {https://doi.org/10.1063/1.37798} {\emph {\bibinfo
  {booktitle} {Linear Accelerator and Beam Optics Codes}}},\ \bibinfo {series}
  {AIP Conf. Proc.}, Vol.\ \bibinfo {volume} {177}\ (\bibinfo {year} {1988})\
  pp.\ \bibinfo {pages} {22--28}\BibitemShut {NoStop}%
\bibitem [{\citenamefont {Crandall}\ \emph {et~al.}(2005)\citenamefont
  {Crandall}, \citenamefont {Billen}, \citenamefont {Mills}, \citenamefont
  {Schrage}, \citenamefont {Stokes}, \citenamefont {Neuschaefer}, \citenamefont
  {Wangler},\ and\ \citenamefont {Young}}]{RFQcodes}%
  \BibitemOpen
  \bibfield  {author} {\bibinfo {author} {\bibfnamefont {K.~R.}\ \bibnamefont
  {Crandall}}, \bibinfo {author} {\bibfnamefont {J.~H.}\ \bibnamefont
  {Billen}}, \bibinfo {author} {\bibfnamefont {R.~S.}\ \bibnamefont {Mills}},
  \bibinfo {author} {\bibfnamefont {D.~L.}\ \bibnamefont {Schrage}}, \bibinfo
  {author} {\bibfnamefont {R.~H.}\ \bibnamefont {Stokes}}, \bibinfo {author}
  {\bibfnamefont {G.~H.}\ \bibnamefont {Neuschaefer}}, \bibinfo {author}
  {\bibfnamefont {T.~P.}\ \bibnamefont {Wangler}},\ and\ \bibinfo {author}
  {\bibfnamefont {L.~M.}\ \bibnamefont {Young}},\ }\href@noop {} {\emph
  {\bibinfo {title} {{RFQ} Design Codes}}},\ \bibinfo {type} {Tech. Rep.}\
  \bibinfo {number} {LA-UR-96-1836}\ (\bibinfo  {institution} {Los Alamos
  National Laboratory},\ \bibinfo {year} {2005})\BibitemShut {NoStop}%
\bibitem [{\citenamefont {Jameson}(2022)}]{Jameson2022}%
  \BibitemOpen
  \bibfield  {author} {\bibinfo {author} {\bibfnamefont {R.~A.}\ \bibnamefont
  {Jameson}},\ }\href@noop {} {\bibinfo {title}
  {{\href{https://arxiv.org/abs/2212.04249}{Elements of Ion Linear Accelerators
  + Calm in the Resonances -- and Other Tales}}}} (\bibinfo {year} {2022}),\
  \Eprint {https://arxiv.org/abs/2212.04249} {arXiv:2212.04249} \BibitemShut
  {NoStop}%
\bibitem [{\citenamefont {{Los Alamos Accelerator Code
  Group}}()}]{LAACGReadme}%
  \BibitemOpen
  \bibfield  {author} {\bibinfo {author} {\bibnamefont {{Los Alamos Accelerator
  Code Group}}},\ }\href@noop {} {\bibinfo {title} {{Los Alamos National
  Laboratory} radio-frequency quadrupole codes: installation notes
  ({ReadMeParmteq.txt})}},\ \bibinfo {howpublished} {installer file dated 2005,
  received by {TRIUMF} in 2020}\BibitemShut {NoStop}%
\bibitem [{\citenamefont {Yee-Rendon}\ \emph {et~al.}(2024)\citenamefont
  {Yee-Rendon}, \citenamefont {Jameson}, \citenamefont {Okamura}, \citenamefont
  {Li}, \citenamefont {Jiang},\ and\ \citenamefont
  {Maus}}]{YeeRendon2024LINACS}%
  \BibitemOpen
  \bibfield  {author} {\bibinfo {author} {\bibfnamefont {B.}~\bibnamefont
  {Yee-Rendon}}, \bibinfo {author} {\bibfnamefont {R.~A.}\ \bibnamefont
  {Jameson}}, \bibinfo {author} {\bibfnamefont {M.}~\bibnamefont {Okamura}},
  \bibinfo {author} {\bibfnamefont {C.}~\bibnamefont {Li}}, \bibinfo {author}
  {\bibfnamefont {P.}~\bibnamefont {Jiang}},\ and\ \bibinfo {author}
  {\bibfnamefont {J.}~\bibnamefont {Maus}},\ }in\ \href
  {https://doi.org/10.18429/JACoW-LINAC2024-TUPB077} {\emph {\bibinfo
  {booktitle} {Proc. 32nd Linear Accelerator Conf. (LINAC'24)}}}\ (\bibinfo
  {publisher} {JACoW},\ \bibinfo {address} {Chicago, IL, USA},\ \bibinfo {year}
  {2024})\ pp.\ \bibinfo {pages} {492--495}\BibitemShut {NoStop}%
\bibitem [{\citenamefont {Schrage}\ \emph {et~al.}(1988)\citenamefont {Schrage}
  \emph {et~al.}}]{Schrage1988LINAC}%
  \BibitemOpen
  \bibfield  {author} {\bibinfo {author} {\bibfnamefont {D.}~\bibnamefont
  {Schrage}} \emph {et~al.},\ }in\ \href@noop {} {\emph {\bibinfo {booktitle}
  {Proc. 1988 Linear Accelerator Conference}}}\ (\bibinfo {address}
  {Williamsburg, VA, USA},\ \bibinfo {year} {1988})\ pp.\ \bibinfo {pages}
  {54--57}\BibitemShut {NoStop}%
\bibitem [{\citenamefont {Schrage}\ \emph {et~al.}(1989)\citenamefont
  {Schrage}, \citenamefont {Young}, \citenamefont {Campbell}, \citenamefont
  {Billen}, \citenamefont {Stovall}, \citenamefont {Martinez}, \citenamefont
  {Clark}, \citenamefont {Bolme}, \citenamefont {Gibbs}, \citenamefont {King},
  \citenamefont {O'Shea}, \citenamefont {Butler} \emph
  {et~al.}}]{Schrage1989NIMB}%
  \BibitemOpen
  \bibfield  {author} {\bibinfo {author} {\bibfnamefont {D.}~\bibnamefont
  {Schrage}}, \bibinfo {author} {\bibfnamefont {L.}~\bibnamefont {Young}},
  \bibinfo {author} {\bibfnamefont {B.}~\bibnamefont {Campbell}}, \bibinfo
  {author} {\bibfnamefont {J.~H.}\ \bibnamefont {Billen}}, \bibinfo {author}
  {\bibfnamefont {J.}~\bibnamefont {Stovall}}, \bibinfo {author} {\bibfnamefont
  {F.}~\bibnamefont {Martinez}}, \bibinfo {author} {\bibfnamefont
  {W.}~\bibnamefont {Clark}}, \bibinfo {author} {\bibfnamefont
  {G.}~\bibnamefont {Bolme}}, \bibinfo {author} {\bibfnamefont
  {S.}~\bibnamefont {Gibbs}}, \bibinfo {author} {\bibfnamefont
  {D.}~\bibnamefont {King}}, \bibinfo {author} {\bibfnamefont {P.}~\bibnamefont
  {O'Shea}}, \bibinfo {author} {\bibfnamefont {T.}~\bibnamefont {Butler}},
  \emph {et~al.},\ }\href {https://doi.org/10.1016/0168-583X(89)90514-4}
  {\bibfield  {journal} {\bibinfo  {journal} {Nucl. Instrum. Methods Phys. Res.
  B}\ }\textbf {\bibinfo {volume} {40/41}},\ \bibinfo {pages} {949} (\bibinfo
  {year} {1989})}\BibitemShut {NoStop}%
\bibitem [{\citenamefont {Nunz}(1990)}]{Nunz1990BEAR}%
  \BibitemOpen
  \bibfield  {author} {\bibinfo {author} {\bibfnamefont {G.~J.}\ \bibnamefont
  {Nunz}},\ }\href@noop {} {\emph {\bibinfo {title}
  {{\href{https://www.osti.gov/biblio/10164015}{Beam Experiments Aboard a
  Rocket ({BEAR}) Project. Final report: Volume 1, Project summary}}}}},\
  \bibinfo {type} {Tech. Rep.}\ \bibinfo {number} {LA-11737-MS, Vol.~1}\
  (\bibinfo  {institution} {Los Alamos National Laboratory},\ \bibinfo {year}
  {1990})\BibitemShut {NoStop}%
\bibitem [{\citenamefont {Kilpatrick}(1957)}]{Kilpatrick1957}%
  \BibitemOpen
  \bibfield  {author} {\bibinfo {author} {\bibfnamefont {W.~D.}\ \bibnamefont
  {Kilpatrick}},\ }\href@noop {} {\bibfield  {journal} {\bibinfo  {journal}
  {Rev. Sci. Instrum.}\ }\textbf {\bibinfo {volume} {28}},\ \bibinfo {pages}
  {824} (\bibinfo {year} {1957})}\BibitemShut {NoStop}%
\bibitem [{\citenamefont {Jameson}\ and\ \citenamefont
  {Schriber}(1986)}]{LA10809}%
  \BibitemOpen
  \bibfield  {author} {\bibinfo {author} {\bibfnamefont {R.~A.}\ \bibnamefont
  {Jameson}}\ and\ \bibinfo {author} {\bibfnamefont {S.~O.}\ \bibnamefont
  {Schriber}},\ }\href@noop {} {\emph {\bibinfo {title}
  {{\href{https://www.osti.gov/biblio/5340420}{Accelerator Technology Program
  Status Report, April--September 1985}}}}},\ \bibinfo {type} {Tech. Rep.}\
  \bibinfo {number} {LA-10809-SR}\ (\bibinfo  {institution} {Los Alamos
  National Laboratory},\ \bibinfo {year} {1986})\ \bibinfo {note}
  {p.~37}\BibitemShut {NoStop}%
\bibitem [{\citenamefont {Jameson}\ and\ \citenamefont
  {Schriber}(1988)}]{LA11295}%
  \BibitemOpen
  \bibfield  {author} {\bibinfo {author} {\bibfnamefont {R.~A.}\ \bibnamefont
  {Jameson}}\ and\ \bibinfo {author} {\bibfnamefont {S.~O.}\ \bibnamefont
  {Schriber}},\ }\href@noop {} {\emph {\bibinfo {title}
  {{\href{https://www.osti.gov/biblio/7126905}{Accelerator Technology Program,
  October 1985--March 1986, Vol.~1}}}}},\ \bibinfo {type} {Tech. Rep.}\
  \bibinfo {number} {LA-11295-SR}\ (\bibinfo  {institution} {Los Alamos
  National Laboratory},\ \bibinfo {year} {1988})\ \bibinfo {note}
  {pp.~52--58}\BibitemShut {NoStop}%
\bibitem [{\citenamefont {O'Shea}\ \emph
  {et~al.}(1989{\natexlab{a}})\citenamefont {O'Shea}, \citenamefont {Schrage},
  \citenamefont {Young}, \citenamefont {Zaugg}, \citenamefont {Lynch},
  \citenamefont {McKenna},\ and\ \citenamefont {Hansborough}}]{OShea1989NIMB}%
  \BibitemOpen
  \bibfield  {author} {\bibinfo {author} {\bibfnamefont {P.~G.}\ \bibnamefont
  {O'Shea}}, \bibinfo {author} {\bibfnamefont {D.~L.}\ \bibnamefont {Schrage}},
  \bibinfo {author} {\bibfnamefont {L.~M.}\ \bibnamefont {Young}}, \bibinfo
  {author} {\bibfnamefont {T.~J.}\ \bibnamefont {Zaugg}}, \bibinfo {author}
  {\bibfnamefont {M.~T.}\ \bibnamefont {Lynch}}, \bibinfo {author}
  {\bibfnamefont {K.~F.}\ \bibnamefont {McKenna}},\ and\ \bibinfo {author}
  {\bibfnamefont {L.~D.}\ \bibnamefont {Hansborough}},\ }\href
  {https://doi.org/10.1016/0168-583X(89)90513-2} {\bibfield  {journal}
  {\bibinfo  {journal} {Nucl. Instrum. Methods Phys. Res. B}\ }\textbf
  {\bibinfo {volume} {40/41}},\ \bibinfo {pages} {946} (\bibinfo {year}
  {1989}{\natexlab{a}})}\BibitemShut {NoStop}%
\bibitem [{\citenamefont {O'Shea}\ \emph {et~al.}(1990)\citenamefont {O'Shea},
  \citenamefont {Butler}, \citenamefont {Lynch}, \citenamefont {McKenna},
  \citenamefont {Pongratz},\ and\ \citenamefont {Zaugg}}]{OShea1990LINAC}%
  \BibitemOpen
  \bibfield  {author} {\bibinfo {author} {\bibfnamefont {P.~G.}\ \bibnamefont
  {O'Shea}}, \bibinfo {author} {\bibfnamefont {T.~A.}\ \bibnamefont {Butler}},
  \bibinfo {author} {\bibfnamefont {M.~T.}\ \bibnamefont {Lynch}}, \bibinfo
  {author} {\bibfnamefont {K.~F.}\ \bibnamefont {McKenna}}, \bibinfo {author}
  {\bibfnamefont {M.~B.}\ \bibnamefont {Pongratz}},\ and\ \bibinfo {author}
  {\bibfnamefont {T.~J.}\ \bibnamefont {Zaugg}},\ }in\ \href
  {https://accelconf.web.cern.ch/l90/papers/th454.pdf} {\emph {\bibinfo
  {booktitle} {Proc. 1990 Linear Accelerator Conference}}}\ (\bibinfo {address}
  {Albuquerque, NM, USA},\ \bibinfo {year} {1990})\ pp.\ \bibinfo {pages}
  {739--742}\BibitemShut {NoStop}%
\bibitem [{\citenamefont {O'Shea}\ \emph
  {et~al.}(1989{\natexlab{b}})\citenamefont {O'Shea}, \citenamefont {Butler},
  \citenamefont {Hansborough}, \citenamefont {Lynch}, \citenamefont {McKenna},
  \citenamefont {Schrage}, \citenamefont {Shubaly}, \citenamefont {Stovall},\
  and\ \citenamefont {Zaugg}}]{OShea1989PAC}%
  \BibitemOpen
  \bibfield  {author} {\bibinfo {author} {\bibfnamefont {P.~G.}\ \bibnamefont
  {O'Shea}}, \bibinfo {author} {\bibfnamefont {T.}~\bibnamefont {Butler}},
  \bibinfo {author} {\bibfnamefont {L.~D.}\ \bibnamefont {Hansborough}},
  \bibinfo {author} {\bibfnamefont {M.~T.}\ \bibnamefont {Lynch}}, \bibinfo
  {author} {\bibfnamefont {K.~F.}\ \bibnamefont {McKenna}}, \bibinfo {author}
  {\bibfnamefont {D.~L.}\ \bibnamefont {Schrage}}, \bibinfo {author}
  {\bibfnamefont {M.~R.}\ \bibnamefont {Shubaly}}, \bibinfo {author}
  {\bibfnamefont {J.~E.}\ \bibnamefont {Stovall}},\ and\ \bibinfo {author}
  {\bibfnamefont {T.~J.}\ \bibnamefont {Zaugg}},\ }in\ \href
  {https://accelconf.web.cern.ch/p89/PDF/PAC1989_1462.PDF} {\emph {\bibinfo
  {booktitle} {Proc. 1989 Particle Accelerator Conference}}}\ (\bibinfo
  {address} {Chicago, IL, USA},\ \bibinfo {year} {1989})\ pp.\ \bibinfo {pages}
  {1462--1464}\BibitemShut {NoStop}%
\bibitem [{\citenamefont {Wangler}\ and\ \citenamefont
  {Griffin}(1985)}]{Wangler1985}%
  \BibitemOpen
  \bibfield  {author} {\bibinfo {author} {\bibfnamefont {T.~P.}\ \bibnamefont
  {Wangler}}\ and\ \bibinfo {author} {\bibfnamefont {C.~E.}\ \bibnamefont
  {Griffin}},\ }\href@noop {} {\emph {\bibinfo {title} {An {RFQ} beam dynamics
  study for {BEAR}}}},\ \bibinfo {type} {Memorandum}\ \bibinfo {number}
  {AT-1:85-348}\ (\bibinfo  {institution} {Los Alamos National Laboratory},\
  \bibinfo {year} {1985})\ \bibinfo {note} {unpublished}\BibitemShut {NoStop}%
\bibitem [{\citenamefont {Koser}\ \emph {et~al.}(2022)\citenamefont {Koser},
  \citenamefont {Waites}, \citenamefont {Winklehner}, \citenamefont {Frey},
  \citenamefont {Adelmann},\ and\ \citenamefont {Conrad}}]{Koser2022}%
  \BibitemOpen
  \bibfield  {author} {\bibinfo {author} {\bibfnamefont {D.}~\bibnamefont
  {Koser}}, \bibinfo {author} {\bibfnamefont {L.}~\bibnamefont {Waites}},
  \bibinfo {author} {\bibfnamefont {D.}~\bibnamefont {Winklehner}}, \bibinfo
  {author} {\bibfnamefont {M.}~\bibnamefont {Frey}}, \bibinfo {author}
  {\bibfnamefont {A.}~\bibnamefont {Adelmann}},\ and\ \bibinfo {author}
  {\bibfnamefont {J.}~\bibnamefont {Conrad}},\ }\href
  {https://doi.org/10.3389/fphy.2022.875889} {\bibfield  {journal} {\bibinfo
  {journal} {Front. Phys.}\ }\textbf {\bibinfo {volume} {10}},\ \bibinfo
  {pages} {875889} (\bibinfo {year} {2022})}\BibitemShut {NoStop}%
\bibitem [{\citenamefont {Ge}\ \emph {et~al.}(2026)\citenamefont {Ge},
  \citenamefont {Ma}, \citenamefont {Zhang}, \citenamefont {Zhong},
  \citenamefont {Yang}, \citenamefont {Guo},\ and\ \citenamefont
  {Lu}}]{Ge2026}%
  \BibitemOpen
  \bibfield  {author} {\bibinfo {author} {\bibfnamefont {Y.-L.}\ \bibnamefont
  {Ge}}, \bibinfo {author} {\bibfnamefont {W.}~\bibnamefont {Ma}}, \bibinfo
  {author} {\bibfnamefont {Z.-Y.}\ \bibnamefont {Zhang}}, \bibinfo {author}
  {\bibfnamefont {Y.}~\bibnamefont {Zhong}}, \bibinfo {author} {\bibfnamefont
  {J.-H.}\ \bibnamefont {Yang}}, \bibinfo {author} {\bibfnamefont {X.-F.}\
  \bibnamefont {Guo}},\ and\ \bibinfo {author} {\bibfnamefont {L.}~\bibnamefont
  {Lu}},\ }\href {https://doi.org/10.1007/s41365-026-01992-5} {\bibfield
  {journal} {\bibinfo  {journal} {Nucl. Sci. Tech.}\ }\textbf {\bibinfo
  {volume} {37}},\ \bibinfo {pages} {170} (\bibinfo {year} {2026})}\BibitemShut
  {NoStop}%
\bibitem [{\citenamefont {Hellert}(2026)}]{Hellert2026commissioning}%
  \BibitemOpen
  \bibfield  {author} {\bibinfo {author} {\bibfnamefont {T.}~\bibnamefont
  {Hellert}},\ }\href {https://arxiv.org/abs/2608.07138} {\bibinfo {title}
  {Autonomous discovery of accelerator commissioning algorithms}} (\bibinfo
  {year} {2026}),\ \bibinfo {note} {v1, submitted to Phys. Rev. Accel. Beams},\
  \Eprint {https://arxiv.org/abs/2608.07138} {arXiv:2608.07138
  [physics.acc-ph]} \BibitemShut {NoStop}%
\bibitem [{\citenamefont {Kaiser}\ \emph {et~al.}(2025)\citenamefont {Kaiser},
  \citenamefont {Lauscher},\ and\ \citenamefont {Eichler}}]{Kaiser2025SciAdv}%
  \BibitemOpen
  \bibfield  {author} {\bibinfo {author} {\bibfnamefont {J.}~\bibnamefont
  {Kaiser}}, \bibinfo {author} {\bibfnamefont {A.}~\bibnamefont {Lauscher}},\
  and\ \bibinfo {author} {\bibfnamefont {A.}~\bibnamefont {Eichler}},\ }\href
  {https://doi.org/10.1126/sciadv.adr4173} {\bibfield  {journal} {\bibinfo
  {journal} {Sci. Adv.}\ }\textbf {\bibinfo {volume} {11}},\ \bibinfo {pages}
  {eadr4173} (\bibinfo {year} {2025})}\BibitemShut {NoStop}%
\bibitem [{\citenamefont {Shelbaya}\ \emph {et~al.}(2019)\citenamefont
  {Shelbaya}, \citenamefont {Baartman},\ and\ \citenamefont
  {Kester}}]{Shelbaya2019PRAB}%
  \BibitemOpen
  \bibfield  {author} {\bibinfo {author} {\bibfnamefont {O.}~\bibnamefont
  {Shelbaya}}, \bibinfo {author} {\bibfnamefont {R.}~\bibnamefont {Baartman}},\
  and\ \bibinfo {author} {\bibfnamefont {O.}~\bibnamefont {Kester}},\ }\href
  {https://doi.org/10.1103/PhysRevAccelBeams.22.114602} {\bibfield  {journal}
  {\bibinfo  {journal} {Phys. Rev. Accel. Beams}\ }\textbf {\bibinfo {volume}
  {22}},\ \bibinfo {pages} {114602} (\bibinfo {year} {2019})}\BibitemShut
  {NoStop}%
\bibitem [{\citenamefont {Grote}\ \emph {et~al.}(2005)\citenamefont {Grote},
  \citenamefont {Friedman}, \citenamefont {Vay},\ and\ \citenamefont
  {Haber}}]{Warp}%
  \BibitemOpen
  \bibfield  {author} {\bibinfo {author} {\bibfnamefont {D.~P.}\ \bibnamefont
  {Grote}}, \bibinfo {author} {\bibfnamefont {A.}~\bibnamefont {Friedman}},
  \bibinfo {author} {\bibfnamefont {J.-L.}\ \bibnamefont {Vay}},\ and\ \bibinfo
  {author} {\bibfnamefont {I.}~\bibnamefont {Haber}},\ }in\ \href
  {https://doi.org/10.1063/1.1893366} {\emph {\bibinfo {booktitle} {16th Int.
  Workshop on ECR Ion Sources}}},\ \bibinfo {series} {AIP Conf. Proc.}, Vol.\
  \bibinfo {volume} {749}\ (\bibinfo {year} {2005})\ pp.\ \bibinfo {pages}
  {55--58}\BibitemShut {NoStop}%
\bibitem [{\citenamefont {Kalvas}\ \emph {et~al.}(2010)\citenamefont {Kalvas},
  \citenamefont {Tarvainen}, \citenamefont {Ropponen}, \citenamefont
  {Steczkiewicz}, \citenamefont {{\"A}rje},\ and\ \citenamefont
  {Clark}}]{Kalvas2010}%
  \BibitemOpen
  \bibfield  {author} {\bibinfo {author} {\bibfnamefont {T.}~\bibnamefont
  {Kalvas}}, \bibinfo {author} {\bibfnamefont {O.}~\bibnamefont {Tarvainen}},
  \bibinfo {author} {\bibfnamefont {T.}~\bibnamefont {Ropponen}}, \bibinfo
  {author} {\bibfnamefont {O.}~\bibnamefont {Steczkiewicz}}, \bibinfo {author}
  {\bibfnamefont {J.}~\bibnamefont {{\"A}rje}},\ and\ \bibinfo {author}
  {\bibfnamefont {H.}~\bibnamefont {Clark}},\ }\href@noop {} {\bibfield
  {journal} {\bibinfo  {journal} {Rev. Sci. Instrum.}\ }\textbf {\bibinfo
  {volume} {81}},\ \bibinfo {pages} {02B703} (\bibinfo {year}
  {2010})}\BibitemShut {NoStop}%
\bibitem [{\citenamefont {{TRIUMF Beam Physics
  Group}}(2026{\natexlab{a}})}]{IbsimuRepo}%
  \BibitemOpen
  \bibfield  {author} {\bibinfo {author} {\bibnamefont {{TRIUMF Beam Physics
  Group}}},\ }\href@noop {} {\bibinfo {title}
  {{\href{https://gitlab.triumf.ca/beamphys/ibsimu}{{IBSimu} with {RFQ}
  extension}}}},\ \bibinfo {howpublished}
  {\url{https://gitlab.triumf.ca/beamphys/ibsimu}} (\bibinfo {year}
  {2026}{\natexlab{a}})\BibitemShut {NoStop}%
\bibitem [{\citenamefont {Louis}(1970)}]{Louis1970}%
  \BibitemOpen
  \bibfield  {author} {\bibinfo {author} {\bibfnamefont {R.}~\bibnamefont
  {Louis}},\ }\href@noop {} {\emph {\bibinfo {title} {A guide to relaxing at
  {U.B.C.}}}},\ \bibinfo {type} {Design Note}\ \bibinfo {number}
  {TRI-DN-69-13}\ (\bibinfo  {institution} {TRIUMF},\ \bibinfo {year}
  {1970})\BibitemShut {NoStop}%
\bibitem [{\citenamefont {Houtman}\ \emph {et~al.}(1992)\citenamefont
  {Houtman}, \citenamefont {Jones},\ and\ \citenamefont {Kost}}]{Houtman1992}%
  \BibitemOpen
  \bibfield  {author} {\bibinfo {author} {\bibfnamefont {H.}~\bibnamefont
  {Houtman}}, \bibinfo {author} {\bibfnamefont {F.~W.}\ \bibnamefont {Jones}},\
  and\ \bibinfo {author} {\bibfnamefont {C.~J.}\ \bibnamefont {Kost}},\ }in\
  \href@noop {} {\emph {\bibinfo {booktitle} {Proc. 13th Int. Conf. on
  Cyclotrons and their Applications (Cyclotrons'92)}}}\ (\bibinfo {address}
  {Vancouver, Canada},\ \bibinfo {year} {1992})\ pp.\ \bibinfo {pages}
  {411--414}\BibitemShut {NoStop}%
\bibitem [{\citenamefont {{TRIUMF Beam Physics
  Group}}(2026{\natexlab{b}})}]{Relax3dRepo}%
  \BibitemOpen
  \bibfield  {author} {\bibinfo {author} {\bibnamefont {{TRIUMF Beam Physics
  Group}}},\ }\href@noop {} {\bibinfo {title}
  {{\href{https://gitlab.triumf.ca/beamphys/relax3d}{{RELAX3D}}}}},\ \bibinfo
  {howpublished} {\url{https://gitlab.triumf.ca/beamphys/relax3d}} (\bibinfo
  {year} {2026}{\natexlab{b}})\BibitemShut {NoStop}%
\bibitem [{\citenamefont {Malinen}\ and\ \citenamefont
  {R{\aa}back}(2013)}]{Elmer}%
  \BibitemOpen
  \bibfield  {author} {\bibinfo {author} {\bibfnamefont {M.}~\bibnamefont
  {Malinen}}\ and\ \bibinfo {author} {\bibfnamefont {P.}~\bibnamefont
  {R{\aa}back}},\ }in\ \href@noop {} {\emph {\bibinfo {booktitle} {Multiscale
  Modelling Methods for Applications in Materials Science}}},\ \bibinfo
  {series} {IAS Series}, Vol.~\bibinfo {volume} {19},\ \bibinfo {editor}
  {edited by\ \bibinfo {editor} {\bibfnamefont {I.}~\bibnamefont {Kondov}}\
  and\ \bibinfo {editor} {\bibfnamefont {G.}~\bibnamefont {Sutmann}}}\
  (\bibinfo  {publisher} {Forschungszentrum J{\"u}lich},\ \bibinfo {year}
  {2013})\ pp.\ \bibinfo {pages} {101--113}\BibitemShut {NoStop}%
\bibitem [{\citenamefont {{Anthropic}}(2026)}]{ClaudeCode}%
  \BibitemOpen
  \bibfield  {author} {\bibinfo {author} {\bibnamefont {{Anthropic}}},\
  }\href@noop {} {\bibinfo {title}
  {{\href{https://claude.com/claude-code}{Claude Code}}}} (\bibinfo {year}
  {2026}),\ \bibinfo {note} {{AI} coding assistant; model Claude Opus
  5.5}\BibitemShut {NoStop}%
\bibitem [{\citenamefont {Koscielniak}\ \emph {et~al.}(1996)\citenamefont
  {Koscielniak}, \citenamefont {Root}, \citenamefont {Lee}, \citenamefont
  {Laxdal},\ and\ \citenamefont {Grguric}}]{Koscielniak1996ISAC}%
  \BibitemOpen
  \bibfield  {author} {\bibinfo {author} {\bibfnamefont {S.}~\bibnamefont
  {Koscielniak}}, \bibinfo {author} {\bibfnamefont {L.}~\bibnamefont {Root}},
  \bibinfo {author} {\bibfnamefont {R.}~\bibnamefont {Lee}}, \bibinfo {author}
  {\bibfnamefont {R.}~\bibnamefont {Laxdal}},\ and\ \bibinfo {author}
  {\bibfnamefont {I.}~\bibnamefont {Grguric}},\ }in\ \href@noop {} {\emph
  {\bibinfo {booktitle} {Proc. 1996 Linear Accelerator Conference}}}\ (\bibinfo
  {address} {Geneva, Switzerland},\ \bibinfo {year} {1996})\ pp.\ \bibinfo
  {pages} {402--404}\BibitemShut {NoStop}%
\bibitem [{\citenamefont {Crandall}(1983)}]{Crandall1983LA9695}%
  \BibitemOpen
  \bibfield  {author} {\bibinfo {author} {\bibfnamefont {K.~R.}\ \bibnamefont
  {Crandall}},\ }\href@noop {} {\emph {\bibinfo {title} {Effects of Vane-Tip
  Geometry on the Electric Fields in Radio-Frequency Quadrupole Linacs}}},\
  \bibinfo {type} {Tech. Rep.}\ \bibinfo {number} {LA-9695-MS}\ (\bibinfo
  {institution} {Los Alamos National Laboratory},\ \bibinfo {year}
  {1983})\BibitemShut {NoStop}%
\bibitem [{\citenamefont {Storn}\ and\ \citenamefont
  {Price}(1997)}]{StornPrice1997}%
  \BibitemOpen
  \bibfield  {author} {\bibinfo {author} {\bibfnamefont {R.}~\bibnamefont
  {Storn}}\ and\ \bibinfo {author} {\bibfnamefont {K.}~\bibnamefont {Price}},\
  }\href@noop {} {\bibfield  {journal} {\bibinfo  {journal} {J. Global Optim.}\
  }\textbf {\bibinfo {volume} {11}},\ \bibinfo {pages} {341} (\bibinfo {year}
  {1997})}\BibitemShut {NoStop}%
\bibitem [{\citenamefont {Baartman}(2019)}]{Baartman2019BN}%
  \BibitemOpen
  \bibfield  {author} {\bibinfo {author} {\bibfnamefont {R.}~\bibnamefont
  {Baartman}},\ }\href@noop {} {\emph {\bibinfo {title} {{ARIEL} Quad Effective
  Lengths, Fringe Field Integrals}}},\ \bibinfo {type} {Beam Physics Note}\
  \bibinfo {number} {TRI-BN-19-22}\ (\bibinfo  {institution} {TRIUMF},\
  \bibinfo {year} {2019})\BibitemShut {NoStop}%
\bibitem [{\citenamefont {Bhatia}\ \emph {et~al.}(1991)\citenamefont {Bhatia},
  \citenamefont {Billen}, \citenamefont {Cucchetti}, \citenamefont {Guy},
  \citenamefont {Neuschaefer},\ and\ \citenamefont {Young}}]{Bhatia1991PAC}%
  \BibitemOpen
  \bibfield  {author} {\bibinfo {author} {\bibfnamefont {T.~S.}\ \bibnamefont
  {Bhatia}}, \bibinfo {author} {\bibfnamefont {J.~H.}\ \bibnamefont {Billen}},
  \bibinfo {author} {\bibfnamefont {A.}~\bibnamefont {Cucchetti}}, \bibinfo
  {author} {\bibfnamefont {F.~W.}\ \bibnamefont {Guy}}, \bibinfo {author}
  {\bibfnamefont {G.}~\bibnamefont {Neuschaefer}},\ and\ \bibinfo {author}
  {\bibfnamefont {L.~M.}\ \bibnamefont {Young}},\ }in\ \href@noop {} {\emph
  {\bibinfo {booktitle} {Proc. 1991 Particle Accelerator Conf. (PAC'91)}}}\
  (\bibinfo {year} {1991})\ pp.\ \bibinfo {pages} {1884--1886}\BibitemShut
  {NoStop}%
\bibitem [{\citenamefont {{TRIUMF Beam Physics
  Group}}(2026{\natexlab{c}})}]{TransoptrRepo}%
  \BibitemOpen
  \bibfield  {author} {\bibinfo {author} {\bibnamefont {{TRIUMF Beam Physics
  Group}}},\ }\href@noop {} {\bibinfo {title}
  {{\href{https://gitlab.triumf.ca/beamphys/transoptr}{{TRANSOPTR}}}}},\
  \bibinfo {howpublished} {\url{https://gitlab.triumf.ca/beamphys/transoptr}}
  (\bibinfo {year} {2026}{\natexlab{c}})\BibitemShut {NoStop}%
\end{thebibliography}%

\end{document}